\documentclass[12pt]{article}
\usepackage{amssymb,amsmath,amsthm,amsfonts,amscd}
\usepackage{subfigure}
\usepackage{graphicx}
\usepackage{color}
\usepackage{booktabs}
\usepackage{setspace}
\newcommand\be{\begin{equation}}
\newcommand\ee{\end{equation}}
\newcommand\bea{\begin{eqnarray}}
\newcommand\eea{\end{eqnarray}}

\newcommand{\fatalpha}{{\bf \alpha \kern -0.44em \alpha}}
\newcommand{\fatsigma}{{\bf \sigma \kern -0.54em \sigma}}
\newcommand{\tpchi}{{\bf \chi \kern -0.35em \chi}}
\newcommand{\llambda}{{\bf \lambda \kern -0.45em \lambda}}

\title{\bf Geometric Signatures of Nonclassicality in f-Coherent States}
\author{ S. Mohammadi Almas
 \thanks{sanazmohammadi@uma.ac.ir}
 \\
{\small Department of Physics, University of Mohaghegh Ardabili. P. O. Box 179, Ardabil, Iran.}
}
\date{}
 \pagebreak

\begin{document}
\doublespacing
\maketitle
\newpage 

\begin{abstract}
\par
We investigate the geometric phase and quantum metric as diagnostic tools for characterizing the nonclassical properties of $f$-coherent states. Six representative classes are considered: linear coherent, harmonious, Laguerre-based, Kerr-type, para-Bose, and nonlinear squeezed states. For cyclic evolution generated by the number operator, the geometric phase is found to relate to the mean photon number, while the quantum metric component reflects the photon number variance. Interestingly, the ratio of these two geometric quantities reproduces the Mandel $Q$ parameter, suggesting that information about photon statistics—conventionally obtained through photon counting—may also be accessible through interferometric measurements. The behavior of the geometric phase with state amplitude shows noticeable differences across the state classes studied, and the metric-to-phase ratio appears to offer some indication of nonclassical character. This geometric perspective provides a modest complement to more established characterization techniques in quantum optics and quantum information.

{\bf Keywords: Geometric phase; f-coherent state; Nonclassicality; Metric.}
\end{abstract}

\section{Introduction}
\label{sec:introduction}

The geometric phase, originating in Berry's seminal work \cite{berry1984quantal}, has evolved from a fundamental curiosity to a cornerstone of modern quantum physics. Its generality, as formalized by the kinematic approach \cite{mukunda1993quantum}, extends its relevance far beyond adiabatic cycles, making it a universal feature of quantum evolution. This universality has fueled diverse applications, from robust quantum computation gates \cite{zhu2002implementation, zanardi1999holonomic} and topological phenomena in condensed matter \cite{niu1999adiabatic} to precision measurements in quantum metrology \cite{sjoqvist2015geometric}. Extensions to non-adiabatic \cite{aharonov1987phase} and non-cyclic evolution \cite{samuel1988general} further broadened its applicability.

In parallel, the landscape of quantum optics has been enriched by the development of nonlinear coherent states, also known as $f$-coherent states. These states generalize the standard harmonic oscillator algebra through a deformed annihilation operator, encapsulating nonlinearities inherent in various physical systems such as trapped ions \cite{de1996nonlinear, kis2001nonlinear}, optomechanical cavities, and nonlinear media. Defined as eigenstates of the deformed annihilation operator, different deformation functions give rise to distinct classes of states—each possessing unique nonclassical properties like squeezing \cite{walls1983squeezed}, sub-Poissonian statistics \cite{short1983observation, mandel1979sub}, and photon anti-bunching \cite{kimble1977photon}. Physically realizable examples include harmonious states connected to Susskind–Glogower phase operators \cite{sudarshan1993diagonal}, Laguerre-based states relevant for trapped-ion motion \cite{de1996nonlinear}, Kerr-type states modeling nonlinear media \cite{yurke1986generating}, and nonlinear squeezed states.

The geometric phase has been studied for various quantum states, including coherent states \cite{klauder1985coherent, kuratsuji1988geometric}, squeezed states \cite{mendas1997pancharatnam}, entangled coherent states \cite{Almas2022geometric}, entangled squeezed-coherent states \cite{almas2024geometric}, and more recently, mixed squeezed-coherent states \cite{Almas2025geometric}. These investigations revealed connections between GP and quantum features such as entanglement \cite{Almas2022geometric} and squeezing parameters \cite{almas2024geometric, Almas2025geometric}. Complementing the geometric phase, the quantum metric tensor provides a local geometric characterization of quantum state manifolds \cite{provost1980riemannian}. While the geometric phase captures curvature effects, the quantum metric encodes distances between neighboring quantum states. Together, they form the complete quantum geometric tensor \cite{berry1989quantum} and have found applications in understanding quantum phase transitions \cite{zanardi2007ground}, characterizing topological materials \cite{ozawa2018extracting}, and establishing fundamental bounds in quantum metrology \cite{braunstein1994statistical}. However, the existing literature lacks a unified framework that leverages the synergy of these two geometric quantities as a combined diagnostic for nonclassicality and state discrimination across different nonlinear families.

Standard approaches for characterizing quantum states typically rely on full or partial state reconstruction. Complete quantum state tomography provides exhaustive information but requires a large number of measurements and significant computational resources \cite{smithey1993measurement}. Direct measurement of nonclassicality indicators—such as the Mandel parameter for sub-Poissonian statistics \cite{mandel1979sub, mandel1996optical}, or squeezing parameters based on quadrature variances \cite{walls1983squeezed}—offer simpler alternatives but capture only specific aspects of nonclassicality. The Mandel parameter quantifies deviation from Poissonian statistics, serving as a benchmark for classical behavior. Recent work has further explored various nonclassicality measures and their limitations \cite{sales2012generalized, de2019new}. These scalar measures, however, are generally insufficient for capturing the full variety of behaviors arising from different nonlinearities, as distinct deformation functions can produce similar numerical values for individual indicators. Moreover, such measurements are sensitive to experimental imperfections and photon losses \cite{spagnolo2012phase}. 

We explore a conceptually different, geometry-based approach that exploits the connection between geometric quantities and the deformed algebra. For cyclic evolution generated by the number operator, the geometric phase relates directly to the mean photon number—which is sensitive to the specific deformation—while the quantum metric provides access to the photon number variance. Together, these geometric quantities provide information about photon statistics: the geometric phase exhibits characteristic behavior for different state classes, and their ratio relates to the Mandel parameter, offering some indication of whether a state may be considered classical or nonclassical. Both quantities are in principle experimentally accessible—the geometric phase through standard interferometric techniques \cite{treps2002surpassing} and the quantum metric via periodic driving \cite{ozawa2018extracting} or fidelity susceptibility measurements \cite{brun2004measuring}—suggesting potential realizability with existing experimental setups. In this work, we examine these geometric quantities for six major classes of $f$-coherent states—linear coherent, harmonious, Laguerre-based, Kerr-type, para-Bose, and nonlinear squeezed states—and observe distinct patterns in their behavior. In particular, we find that the ratio of the quantum metric to the geometric phase reproduces the Mandel $Q$ parameter, establishing a direct link between geometry and photon statistics. We discuss how this connection might augment existing characterization methods by offering a geometric pathway to nonclassicality detection.

The paper is organized as follows. Section~\ref{sec:states} introduces the six classes of $f$-coherent states. Section~\ref{sec:framework} outlines the theoretical framework. Section~\ref{sec:results} presents numerical results and discusses the connection between geometry and photon statistics. Section~\ref{sec:experimental} describes experimental accessibility. Section~\ref{sec:conclusion} summarizes our findings.

\section{Overview of Nonlinear Coherent States}
\label{sec:states}
Coherent states (CSs), introduced by Schr\"odinger as minimum-uncertainty Gaussian wavepackets for the harmonic oscillator, provide a crucial bridge between quantum and classical physics. Over recent decades, significant efforts have been directed toward generalizing CSs to exhibit nonclassical behaviors, leading to various constructs such as Schr\"odinger cat states and nonlinear coherent states (NLCSs) \cite{de1996nonlinear, man1997f}. The NLCSs, often termed $f$-coherent states, arise naturally in systems with energy-dependent frequencies or nonlinear interactions. Formally, they are defined within the framework of an $f$-deformed oscillator algebra, characterized by the generators $\{A = a f(N), A^\dagger = f(N) a^\dagger, N = a^\dagger a\}$. These operators satisfy deformed commutation relations: $[N,A] = -A$, $[N,A^\dagger] = A^\dagger$, and $[A,A^\dagger] = (N+1)f^2(N+1) - Nf^2(N)$. The central object is the nonlinearity function $f(N)$, an operator-valued function of the number operator.

A fundamental class of NLCSs is defined as the right-hand eigenvectors of the deformed annihilation operator:
\begin{equation}
A |\alpha, f\rangle = \alpha |\alpha, f\rangle.
\end{equation}
In the Fock basis, these states take the form:
\begin{equation}
|\alpha, f\rangle = \mathcal{N}_f(\alpha) \sum_{n=0}^{\infty} \frac{\alpha^n}{\sqrt{n!} \,[f(n)]!} |n\rangle,
\label{eq:f_state_general}
\end{equation}
where $[f(n)]! \equiv f(1)f(2)\cdots f(n)$ with $[f(0)]! \equiv 1$, and $\mathcal{N}_f(\alpha)$ is the normalization constant. Setting $f(n)=1$ recovers the standard Glauber coherent states. NLCSs are known to exhibit a rich array of nonclassical properties, including quadrature squeezing, sub-Poissonian statistics, and photon anti-bunching \cite{de1996nonlinear, man1997f}. While numerous nonlinearity functions have been proposed theoretically, only a select few correspond to physically realizable systems. In this work, we focus on six prominent and physically motivated classes of single-mode states, which we now describe in detail.

\subsection{Linear Coherent States (LCSs)}
These are the canonical coherent states (CSs), obtained with $f_1(n)=1$. They are given by 
\begin{equation}
|\alpha\rangle = e^{-|\alpha|^2/2}\sum_{n=0}^{\infty} \frac{\alpha^n}{\sqrt{n!}}|n\rangle,
\end{equation}
and represent the classical limit of the quantum harmonic oscillator, serving as our reference for comparison \cite{gerry2006introductory}.

\subsection{Harmonious States (HSs)}
Defined by the nonlinearity function $f_h(n) = 1/\sqrt{n}$, harmonious states represent a well-known nonclassical family. Their explicit form is:
\begin{equation}
|\alpha, f_h\rangle = \sqrt{1-|\alpha|^2} \sum_{n=0}^{\infty} \alpha^n |n\rangle, \quad |\alpha|<1.
\end{equation}
The subscript 'h' denotes their connection to the Susskind–Glogower phase operators \cite{sudarshan1993diagonal}. These states are defined on a unit disk in phase space and exhibit distinct nonclassical features such as pronounced oscillations in their photon number distribution. They have been studied extensively in quantum optics \cite{sudarshan1993diagonal} and form the basis for constructing various entangled resources for quantum information protocols \cite{anbaraki2018non, anbaraki2017entangled, dehghani2019nonclassical}.

\subsection{Laguerre-Based States (LBSs)}
This class is characterized by the nonlinearity function derived from associated Laguerre polynomials:
\begin{equation}
f_v(n) = \frac{L_n^1(|\eta|^2)}{(n+1)L_n^0(|\eta|^2)},
\end{equation}
where $\eta$ is the Lamb-Dicke parameter. The corresponding states are:
\begin{equation}
|\alpha, f_v\rangle = \mathcal{N}_v(\alpha) \sum_{n=0}^{\infty} \frac{\alpha^n}{\sqrt{n!} \,[f_v(n)]!} |n\rangle.
\end{equation}
These states are of paramount physical importance as they accurately describe the stationary states of the center-of-mass motion of a trapped ion driven by a bi-chromatic laser field, particularly beyond the Lamb-Dicke regime \cite{de1996nonlinear}. They display nonclassical phenomena like amplitude squeezing and self-splitting in phase space, accompanied by quantum interference effects.

\subsection{Kerr-Type States (KTSs)}
Modeling the anharmonic oscillator with a $\chi^{(3)}$ (Kerr) nonlinearity, this class uses the function:
\begin{equation}
f_y(n) = \sqrt{1 - \frac{\chi}{\nu}(1 - n^{k-1})},
\end{equation}
where $\chi$ is the anharmonicity parameter ($0<\chi<\nu$), $\nu$ is the field frequency, and $k$ is an integer ($k > 1$). For the specific case $k=2$, the Hamiltonian corresponds to the Kerr medium, and the states become:
\begin{equation}
|\alpha, f_y\rangle = \mathcal{N}_y(\alpha) \sum_{n=0}^{\infty} \frac{\alpha^n}{\sqrt{n!} \,[f_y(n)]!} |n\rangle.
\end{equation}
Kerr-type states are central to the study of nonlinear optics and quantum information processing, where they model photon-number dependent phase shifts and can generate macroscopic quantum superpositions (cat states) \cite{yurke1986generating}.

\subsection{Para-Bose Nonlinear Coherent States (PBNCSs)}
These states are characterized by the nonlinearity function
\begin{equation}
f_w(n) = 1 + \lambda \left( \frac{1 - (-1)^n}{n} \right),
\end{equation}
where $\lambda=(p-1)/2$ and $p$ is the para-Bose order \cite{dehghani2020photon}. Such parity-deformed fields exhibit distinct nonclassical statistics and can facilitate entanglement transfer in quantum networks \cite{dehghani2019entanglement}. Furthermore, they form the basis of a generalized Jaynes–Cummings model capable of generating maximally entangled states \cite{dehghani2016parity}. Proposals for their quantum simulation using trapped ions also exist \cite{rodriguez2017quantum}.

\subsection{Nonlinear Squeezed States (NSSs)}
As a nonlinear generalization of the squeezed vacuum, this class of states is constructed via the nonlinearity function:
\begin{equation}
f_s(n) = \frac{1}{\sqrt{n\cosh r + \sinh r \sqrt{n(n-1)}}},
\end{equation}
where $r$ is the squeezing parameter. This specific form emerges naturally within the framework of $f$-deformed squeezed states, where the standard bosonic operators are replaced by their deformed counterparts $\hat{A} = \hat{a} f(\hat{n})$ and $\hat{A}^\dagger = f(\hat{n}) \hat{a}^\dagger$ \cite{noormandipour2014f}. The corresponding nonlinear coherent state is:
\begin{equation}
|\alpha, f_s\rangle = \mathcal{N}_s(\alpha) \sum_{n=0}^{\infty} \frac{\alpha^n}{\sqrt{n!} \,[f_s(n)]!} |n\rangle.
\end{equation}
These states exhibit pronounced nonclassical behavior, characterized by a significant redistribution of photon number probabilities toward higher Fock components, resulting in strong quadrature squeezing and enhanced photon number variance.
\section{Geometric Phase and Quantum Metric}
\label{sec:framework}

The geometric phase acquired under cyclic evolution generated by the number operator $\hat{n}$ is computed. For an initial state $|\psi(0)\rangle$ undergoing the transformation $U(\phi)=e^{-i\phi\hat{n}}$, the evolved state is $|\psi(\phi)\rangle = e^{-i\phi\hat{n}}|\psi(0)\rangle$. After a full cycle ($\phi=2\pi$), the total phase $\Phi_{\text{total}} = \arg\langle\psi(0)|\psi(2\pi)\rangle = 0$. The dynamical phase is
\begin{equation}
\Phi_D = -i\int_0^{2\pi} d\phi\,\langle\psi(\phi)|\partial_\phi\psi(\phi)\rangle = -2\pi\langle\hat{n}\rangle.
\end{equation}
Following the definition $\Phi_G = \Phi_{\text{total}} - \Phi_D$ \cite{mukunda1993quantum}, the geometric phase is obtained as:
\begin{equation}
\Phi_G = 2\pi\langle\hat{n}\rangle \quad (\text{mod } 2\pi).
\label{eq:GP_general}
\end{equation}
For an arbitrary $f$-coherent state, this leads to the working formula:
\begin{equation}
\Phi_G^f = 2\pi \, \frac{\displaystyle\sum_{n=0}^{\infty} n \, \frac{|\alpha|^{2n}}{n! \, |[f(n)]!|^2}}{\displaystyle\sum_{n=0}^{\infty} \frac{|\alpha|^{2n}}{n! \, |[f(n)]!|^2}}.
\label{eq:GP_calc}
\end{equation}
For the linear coherent state ($f(n)=1$), Eq.~(\ref{eq:GP_calc}) simplifies to $\Phi_G^{\text{LCS}} = 2\pi|\alpha|^2$. For harmonious states, the sums can be evaluated analytically, giving $\Phi_G^{\text{HS}} = 2\pi|\alpha|^2/(1-|\alpha|^2)$ for $|\alpha|<1$. For the remaining four classes (LBS, KTS, PBNCS, NSS), the factorial structure $[f(n)]!$ prevents a closed-form expression, and we evaluate $\Phi_G$ numerically by truncating the series at a sufficiently large $n_{\max}$ such that the contribution of higher terms is below $10^{-10}$.

The quantum metric tensor characterizes the local geometry of quantum state manifolds \cite{kolodrubetz2017geometry}. For pure states $|\psi(\boldsymbol{\lambda})\rangle$ parameterized by $\boldsymbol{\lambda}=(\rho, \theta)$ where $\alpha = \rho e^{i\theta}$, the metric components are defined as
\begin{equation}
g_{\mu\nu}(\boldsymbol{\lambda}) = \text{Re}\bigl[ \langle\partial_\mu\psi|\partial_\nu\psi\rangle - \langle\partial_\mu\psi|\psi\rangle\langle\psi|\partial_\nu\psi\rangle \bigr].
\end{equation}
A direct calculation for general $f$-coherent states yields the exact analytic results:
\begin{align}
g_{\theta\theta} &= \langle\hat{n}^2\rangle - \langle\hat{n}\rangle^2 = \text{Var}(n), \label{eq:g_thetatheta} \\
g_{\rho\rho} &= \frac{1}{\rho^{2}}\bigl(\langle n^2\rangle-\langle n\rangle^2\bigr) = \frac{1}{\rho^{2}}\,\text{Var}(n), \label{eq:g_rhorho} \\
g_{\rho\theta} &= 0 . \label{eq:g_rhotheta}
\end{align}
These results lead to a universal ratio independent of the specific nonlinearity function $f(n)$:
\begin{equation}
\frac{g_{\theta\theta}}{g_{\rho\rho}} = \rho^{2}.
\label{eq:universal_ratio}
\end{equation}

\section{Numerical Results}
\label{sec:results}
In this section, we first examine how the geometric phase itself—through its dependence on the mean photon number—responds to different nonlinearity functions, providing a fingerprint for distinguishing various classes of f-coherent states. Then, we show that combining the geometric phase with the quantum metric yields a direct probe of nonclassicality.

\begin{figure}[htbp]
\centering
\includegraphics[width=0.85\textwidth]{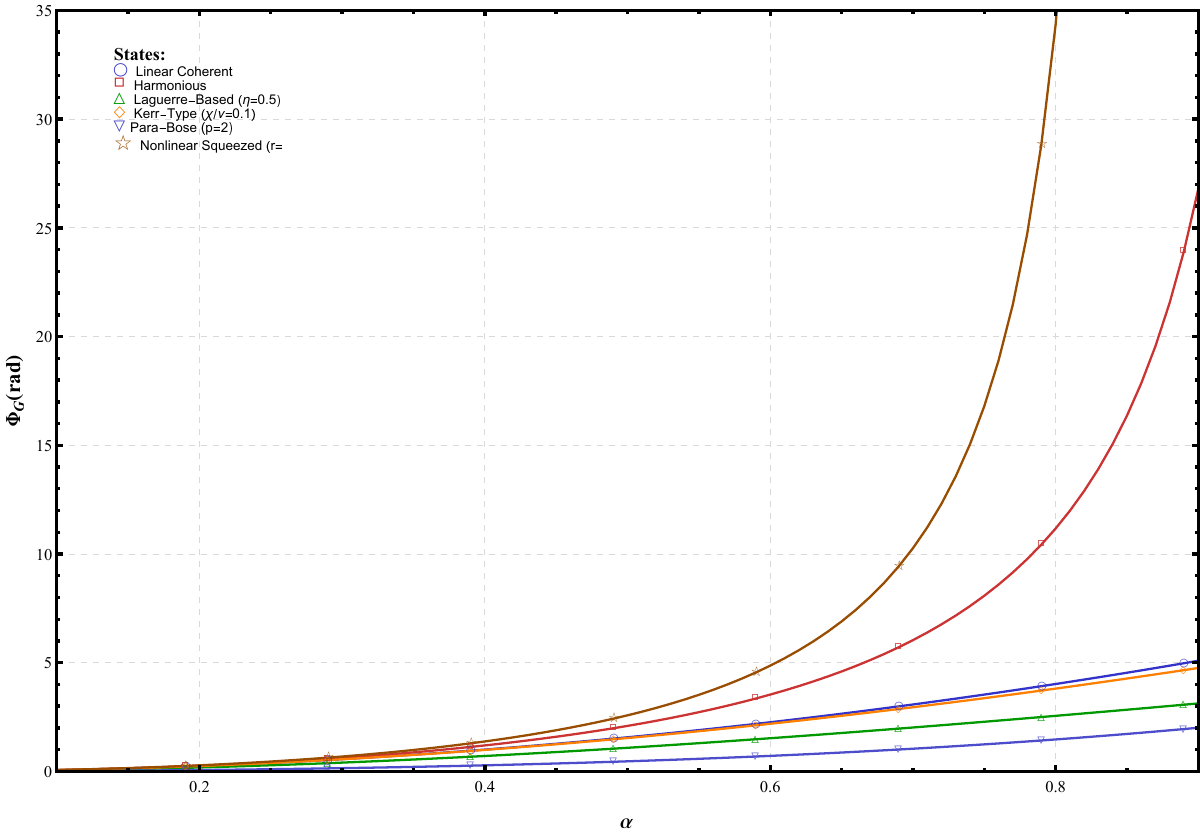}
\caption{Geometric phase $\Phi_G$ versus $\alpha$ for six classes of $f$-coherent states.}
\label{fig:gp_vs_alpha}
\end{figure}

The geometric phase, calculated via Eq.~(\ref{eq:GP_calc}) for the six classes with representative parameters ($\eta=0.5$ for LBS, $\chi/\nu=0.1$ and $k=2$ for KTS, $p=2$ for PBNCS, and $r=0.3$ for NSS), reveals distinctive patterns. Figure \ref{fig:gp_vs_alpha} shows $\Phi_G$ versus $\alpha$, revealing distinctive nonlinearity fingerprints. At very small amplitudes, the phase curves nearly overlap, making it difficult to distinguish between them. However, as $\alpha$ increases, distinct patterns emerge. The NSS exhibit the most dramatic response, with an explosive enhancement that surpasses all other classes as $\alpha$ increases, owing to their strongly amplified high-Fock components. The HS display a pronounced hyperbolic growth, consistent with their analytic form. In contrast, the KTS closely track the LCS, which follow the expected quadratic dependence, albeit with a slight suppression. The LBS and PBNCS both show progressive suppression relative to the linear case, with PBNCS being the most inhibited across the entire $\alpha$ range.

\begin{figure}[htbp]
\centering
\includegraphics[width=0.85\textwidth]{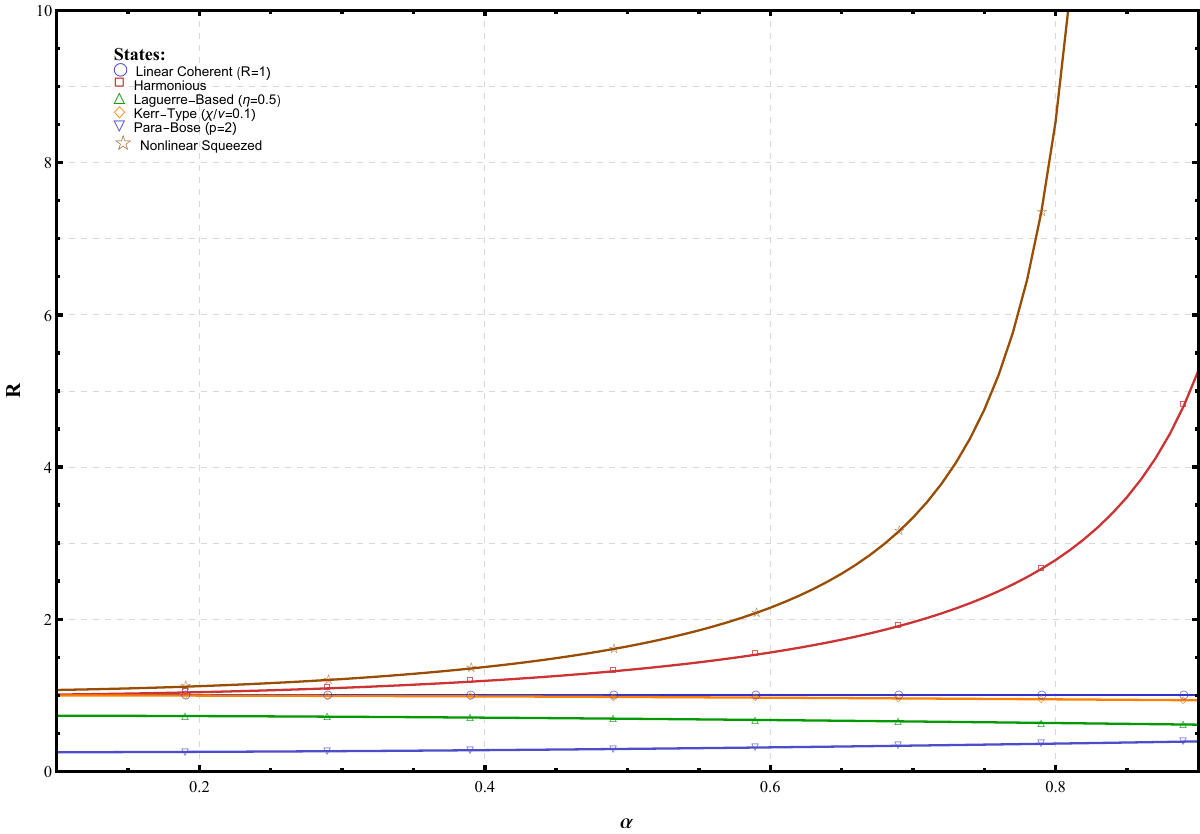}
\caption{Enhancement factor $R$ versus $\alpha$.}
\label{fig:enhancement}
\end{figure}

The enhancement factor \( R = \Phi_G / \Phi_G^{\text{LCS}} \), plotted in Fig.~\ref{fig:enhancement}, reveals a clear hierarchy of nonlinearity signatures. The PBNCS and LBS are consistently suppressed, with \( R < 1 \) across the entire \( \alpha \) range; PBNCS shows the strongest suppression of all classes. The KTS remains essentially independent of \( \alpha \), staying near \( R \approx 1 \) at all amplitudes, reflecting its weak nonlinear character. In contrast, the HS and NSS both start near unity for small \( \alpha \), but diverge markedly as \( \alpha \) increases. The HS follows a distinct hyperbolic growth \( R \approx 1/(1-|\alpha|^2) \), characteristic of its analytic form, while the NSS exhibits particularly rapid enhancement, ultimately reaching the highest values. This sharp separation—permanent suppression for PBNCS and LBS, amplitude-independent unity for KTS, hyperbolic growth for HS, and strong super-linear enhancement for NSS—provides a direct visual fingerprint that clearly distinguishes each nonlinearity type.

\begin{figure}[htbp]
\centering
\subfigure[LBS: $\Phi_G$ vs $\eta$]{\includegraphics[width=7.5cm]{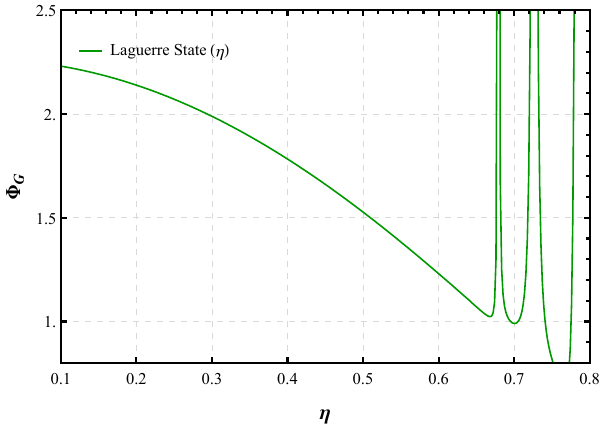}\label{fig:3a}}
\hfill
\subfigure[KTS: $\Phi_G$ vs $\chi/\nu$]{\includegraphics[width=7.5cm]{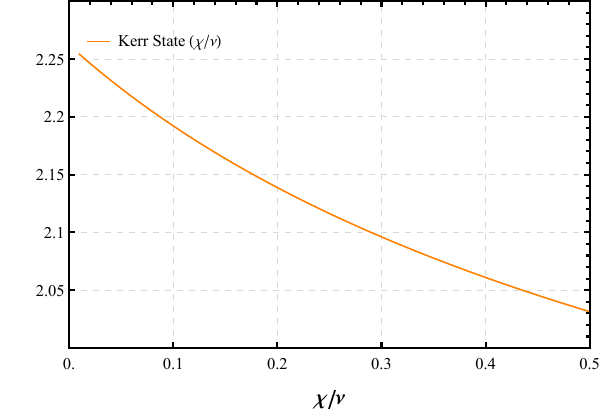}\label{fig:3b}} \\
\subfigure[PBNCS: $\Phi_G$ vs $p$]{\includegraphics[width=7.5cm]{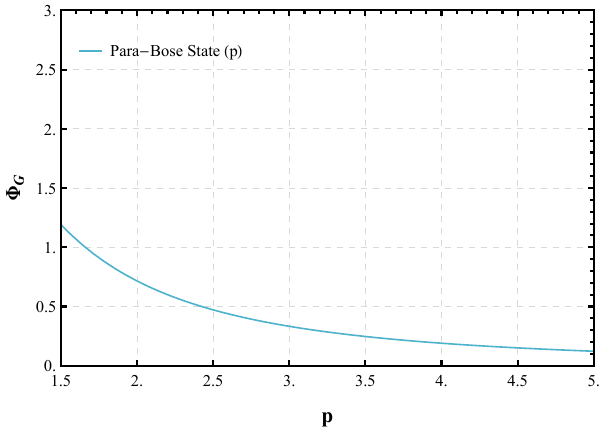}\label{fig:3c}}
\hfill
\subfigure[NSS: $\Phi_G$ vs $r$]{\includegraphics[width=7.5cm]{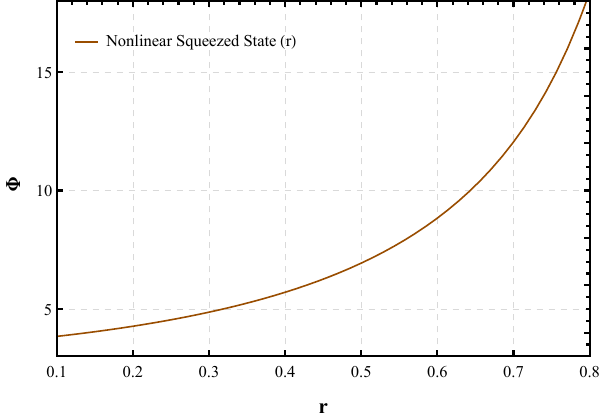}\label{fig:3d}}
\caption{Dependence of $\Phi_G$ on nonlinearity parameters at $\alpha=0.6$.}
\label{fig:parameterdependence}
\end{figure}

The parameter dependence of the geometric phase for each nonlinear state class is systematically investigated through a series of dedicated plots, shown in Fig.~\ref{fig:parameterdependence}. Each panel displays $\Phi_G$ as a function of a specific nonlinearity parameter at a fixed amplitude $\alpha = 0.6$, revealing characteristic signatures. For the LBS, $\Phi_G$ decreases monotonically with the Lamb-Dicke parameter $\eta$, reflecting the gradual suppression of nonlinearity as the system transitions toward the Lamb-Dicke regime. The KTS exhibits a non-linear decrease in $\Phi_G$ with increasing anharmonicity ratio $\chi/\nu$, with the decline becoming more pronounced at higher parameter values. Similarly, the PBNCS shows a comparable non-linear diminishing trend with para-Bose order $p$, though with consistently lower $\Phi_G$ values throughout the range. In stark contrast, the NSS demonstrates a dramatic, quasi-exponential growth of $\Phi_G$ with the squeezing parameter $r$, underscoring the strong enhancement induced by the deformed squeezing operator.

The geometric framework reveals a connection between quantum geometry and standard nonclassicality indicators. Recall that $R = \Phi_G/\Phi_G^{\text{LCS}} = \langle n \rangle / \rho^2$ and $g_{\rho\rho} = \text{Var}(n)/\rho^2$. Their ratio yields:

\begin{equation}
\frac{g_{\rho\rho}}{R} = \frac{\text{Var}(n)/\rho^2}{\langle n \rangle/\rho^2} = \frac{\text{Var}(n)}{\langle n \rangle} \equiv F,
\label{eq:ratio_F}
\end{equation}
where $F$ is the Fano factor, originally introduced in the context of ionization statistics \cite{fano1947ionization} and widely used in quantum optics to characterize photon number fluctuations. Since the Mandel $Q$ parameter is defined as $Q = F - 1 = \text{Var}(n)/\langle n \rangle - 1$ \cite{mandel1979sub, mandel1996optical}, we obtain the relation:

\begin{equation}
 g_{\rho\rho}/R =(Q + 1) .
\label{eq:universal_F_Q}
\end{equation}
This equation indicates that the ratio of two interferometrically accessible geometric quantities—the radial quantum metric component $g_{\rho\rho}$ and the geometric phase enhancement factor $R$—relates to the Fano factor $F$ and, consequently, the Mandel $Q$ parameter. This relation offers a geometric perspective on photon statistics: $g_{\rho\rho}/R = 1$ corresponds to Poissonian statistics ($Q=0$), $g_{\rho\rho}/R < 1$ indicates sub-Poissonian behavior ($Q<0$), and $g_{\rho\rho}/R > 1$ corresponds to super-Poissonian behavior ($Q>0$). 

\begin{figure}[htbp]
\centering
\includegraphics[width=0.85\textwidth]{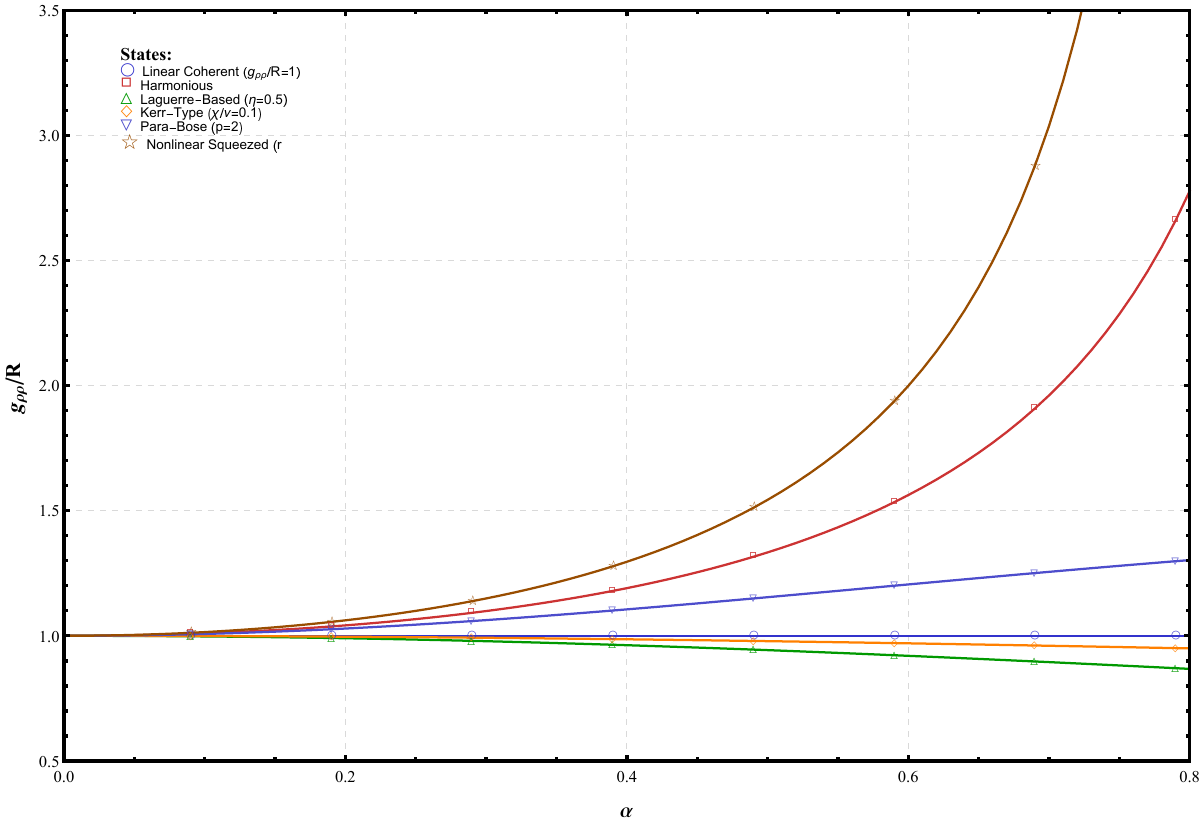}
\caption{Ratio $g_{\rho\rho}/R$ versus $\alpha$ for six state classes. The horizontal line at $g_{\rho\rho}/R = 1$ marks the boundary for Poissonian statistics.}
\label{fig:classification}
\end{figure}

Figure~\ref{fig:classification} illustrates this geometric classification for the six state classes. The LCS sits at $g_{\rho\rho}/R = 1$, consistent with Poissonian statistics. The PBNCS and LBS fall into the region $g_{\rho\rho}/R < 1$, suggesting sub-Poissonian behavior. In contrast, the HS and NSS exhibit $g_{\rho\rho}/R > 1$, indicating super-Poissonian behavior, with NSS showing the most pronounced deviation.

\section{Experimental Accessibility and Potential Applications}
\label{sec:experimental}
\subsection{Feasibility of Geometric Measurements}
\label{subsec:feasibility_measurement}

Interferometric measurement of geometric phases has been successfully demonstrated across various quantum platforms. In optical systems, phase sensitivities below $10^{-3}$ rad are routinely achieved \cite{treps2002surpassing}. For trapped-ion systems---the natural platform for Laguerre-based nonlinear coherent states---high-fidelity geometric phase gates have been implemented with precision suitable for quantum computation \cite{leibfried2003experimental}. These experiments indicate that the cyclic phase evolution central to our approach is experimentally accessible.

The generation of $f$-coherent states has also been explored: harmonious states can be realized via Susskind–Glogower phase operators \cite{carruthers1968phase}, nonlinear squeezed states emerge in degenerate parametric amplification \cite{anderson2017coexistence}, and Laguerre-based nonlinear coherent states have been created and characterized in trapped-ion experiments \cite{kis2001nonlinear, meekhof1996generation}.

A key feature of our geometric approach is that both the geometric phase and the quantum metric can in principle be accessed interferometrically. The quantum metric $g_{\rho\rho}$ can be extracted either through periodic driving \cite{ozawa2018extracting} or via fidelity susceptibility measurements. The latter approach requires only the measurement of the overlap $|\langle \psi(\rho) | \psi(\rho+\delta\rho) \rangle|^2$, which can be implemented using standard interferometric techniques \cite{brun2004measuring, leibfried2003quantum}. This suggests that the quantities discussed here may be accessible with existing experimental setups in quantum optics and trapped-ion platforms.

\subsection{Potential Approach for State Characterization}
\label{subsec:characterization_approach}

The distinct geometric-phase signatures observed in Fig.~\ref{fig:gp_vs_alpha} and the relation between the quantum metric and photon statistics (Eq.~\ref{eq:universal_F_Q}) suggest a possible approach for characterizing $f$-coherent states. For a state whose amplitude $\alpha$ is known from its preparation, one could in principle proceed as follows:

\begin{enumerate}
    \item \textbf{State preparation:} Prepare an $f$-coherent state with a known amplitude $\alpha$ (e.g., calibrated from the driving field used for state generation).
    
    \item \textbf{Cyclic evolution and phase measurement:} Implement the unitary $U(\phi) = e^{-i\phi\hat{n}}$ for $\phi \in [0, 2\pi]$ (e.g., using a Mach–Zehnder interferometer in optics or a Ramsey sequence in trapped ions) and measure the accumulated geometric phase $\Phi_G$.
    
    \item \textbf{Comparison with expected behavior:} Compare the measured $\Phi_G$ with the linear coherent state reference $\Phi_G^{\text{LCS}} = 2\pi|\alpha|^2$. The observed enhancement or suppression, along with its scaling with $\alpha$, may offer clues about the nature of the nonlinearity (see Fig.~\ref{fig:gp_vs_alpha}):
    \begin{itemize}
        \item A phase significantly larger than $\Phi_G^{\text{LCS}}$ might suggest behavior similar to HS or NSS.
        \item A phase close to $\Phi_G^{\text{LCS}}$ could be consistent with LCS or KTS.
        \item A phase notably smaller than $\Phi_G^{\text{LCS}}$ might indicate behavior resembling LBS or PBNCS.
    \end{itemize}
    
    \item \textbf{Quantum metric measurement:} Extract the radial quantum metric component $g_{\rho\rho}$. Following Ref. \cite{ozawa2018extracting}, apply a weak periodic modulation $\rho(t) = \rho_0 + 2(\mathcal{E}/\hbar\omega)\cos(\omega t)$, where $\mathcal{E}$ is the modulation amplitude and $\omega$ is the modulation frequency. Measure the excitation rate $\Gamma(\omega)$ as a function of frequency and compute the integrated rate $\Gamma_{\text{int}} = \int d\omega\,\Gamma(\omega)$, which relates to the metric via $\Gamma_{\text{int}} = (2\pi\mathcal{E}^2/\hbar^2) g_{\rho\rho}$.

Alternatively, one can measure the fidelity susceptibility $\chi_F(\rho) = |\langle \psi(\rho) | \psi(\rho+\delta\rho) \rangle|^2$, which relates to the metric via $g_{\rho\rho} = \chi_F(\rho)/(\delta\rho)^2$ for infinitesimal $\delta\rho$. This fidelity measurement can be implemented using standard interferometric techniques \cite{brun2004measuring}, where the overlap between two quantum states is extracted from the visibility of interference fringes. For trapped-ion implementations, established Ramsey interferometry sequences can be employed \cite{leibfried2003quantum}. This approach requires only two measurements—at amplitudes $\rho$ and $\rho+\delta\rho$—making it particularly resource-efficient.

Having obtained both $\Phi_G$ and $g_{\rho\rho}$, compute the ratio $g_{\rho\rho}/R$. According to Eq.~(\ref{eq:universal_F_Q}), this directly gives the Fano factor $F$ and Mandel $Q$ parameter, providing a geometric determination of the photon statistics—without direct photon counting.
    
    \item \textbf{Parameter dependence (optional):} If experimental control over a relevant nonlinearity parameter (e.g., squeezing $r$ for NSS or Lamb–Dicke $\eta$ for LBS) is available, varying it and observing the change in $\Phi_G$ could provide additional information for comparison with theoretical predictions.
\end{enumerate}

This approach would require only a modest number of measurements, potentially offering a complement to more resource-intensive characterization methods such as full tomography.

\subsection{Discussion of Practical Considerations}
\label{subsec:practical_considerations}

The phase differences observed in Fig.~\ref{fig:gp_vs_alpha} appear to lie within modern interferometric resolution limits. Table~\ref{tab:GP_values} shows typical values at $\alpha = 0.6$. The largest phase separation, $\Delta\Phi_G \approx 4.15$ rad (between NSS and PBNCS), and the smallest, $\Delta\Phi_G \approx 0.07$ rad (between LCS and KTS), both exceed typical noise floors ($10^{-3}$--$10^{-2}$ rad) reported in optical \cite{treps2002surpassing} and trapped-ion \cite{leibfried2003experimental} interferometers, suggesting that such measurements are in principle feasible.

Several factors may influence the practicality of this approach:
\begin{itemize}
    \item \textbf{Efficiency:} Measuring $\Phi_G$ requires relatively few phase measurements compared to the exponential scaling of full tomography.
    \item \textbf{Noise considerations:} The geometric phase, being defined modulo $2\pi$, is insensitive to global phase drifts. Phase measurements in interferometers may also offer some resilience against certain technical noise sources that affect direct photon counting \cite{spagnolo2012phase}.
    \item \textbf{Loss sensitivity:} Since $\Phi_G = 2\pi\langle n\rangle$, it depends only on the first moment of the photon distribution, potentially making it less sensitive to photon loss than measurements of higher-order moments.
    \item \textbf{Experimental requirements:} Both $\Phi_G$ and $g_{\rho\rho}$ could in principle be extracted from variants of the same interferometric setup, though the measurement of $g_{\rho\rho}$ via periodic driving or fidelity susceptibility would require additional experimental control.
\end{itemize}

Recent work in quantum geometry metrology \cite{ozawa2018extracting} has demonstrated that the quantum metric can be measured in realistic experimental settings, suggesting the potential feasibility of the measurements discussed here.

\begin{table}[htbp]
\centering
\caption{Geometric phase and enhancement factor at $\alpha = 0.6$ for the six state classes considered.}
\label{tab:GP_values}
\begin{tabular}{lcc}
\toprule
State Class & $\Phi_G$ (rad) &  $R = \Phi_G/\Phi_G^{\text{LCS}}$ \\
\midrule
Linear coherent (LCS) & 2.26 & 1.00 \\
Harmonious (HS) & 3.53 & 1.56 \\
Laguerre-based (LBS) & 1.53 & 0.68 \\
Kerr-type (KTS) & 2.19 & 0.97 \\
Para-Bose (PBNCS) & 0.72 & 0.32 \\
Nonlinear squeezed (NSS) & 4.87 & 2.15 \\
\bottomrule
\end{tabular}
\end{table}

\section{Conclusion}
\label{sec:conclusion}

We have investigated the geometric phase and quantum metric as diagnostic tools for characterizing $f$-coherent states, examining six physically motivated classes: linear coherent, harmonious, Laguerre-based, Kerr-type, para-Bose, and nonlinear squeezed. For cyclic evolution generated by the number operator, the geometric phase relates directly to the mean photon number, while the quantum metric component reflects the photon number variance. The enhancement factor—defined as the ratio of the geometric phase to that of a linear coherent state—exhibits distinct behavior with amplitude for each state class: harmonious states show hyperbolic growth, nonlinear squeezed states display strong enhancement at larger amplitudes, Kerr-type states remain close to the linear reference, while Laguerre-based and para-Bose states are systematically suppressed, with para-Bose states showing the most pronounced suppression.

A direct connection was established between the ratio of the quantum metric to this enhancement factor and the Mandel $Q$ parameter: \( g_{\rho\rho}/R = Q + 1 \). This relation implies that information about photon statistics—conventionally obtained through photon counting—can in principle be accessed through geometric measurements alone, without direct photon counting. The metric-to-phase ratio thus offers a geometric indicator of nonclassicality through its deviation from Poissonian statistics.

The proposed approach requires only a modest number of interferometric measurements, making it a resource-efficient tool for probing photon statistics. The relevant phase differences lie within the resolution limits of current optical and trapped-ion interferometers, and the reliance on low-order moments may provide some resilience to certain experimental imperfections.

These findings suggest that geometric phase measurements can serve as a useful complement to existing diagnostic tools for studying nonclassical light and quantum resources. Further investigation would be needed to explore extensions to mixed states, multi-mode systems, and non-cyclic evolutions, as well as to assess the practical limitations of the approach in realistic experimental settings.

\bibliographystyle{ieeetr}
\bibliography{references}

\end{document}